\documentclass[12pt]{article}
\usepackage[margin=0.85in]{geometry}

\usepackage{amsmath,amssymb}
\usepackage{graphicx}
\usepackage{xcolor}
\usepackage[normalem]{ulem}
\makeatletter
\let\sout@orig\sout
\renewcommand{\sout}[1]{\ifmmode\text{\sout@orig{\ensuremath{#1}}}\else\sout@orig{#1}\fi}
\makeatother

\usepackage{iftex}
\usepackage{cite}
\usepackage{url}
\usepackage{caption}
\usepackage{float}
\usepackage{setspace}
\usepackage{titlesec}

\usepackage{times}
\ifPDFTeX%
  \usepackage[T1]{fontenc}
  \usepackage[utf8]{inputenc}
  \usepackage{textcomp}
\else
  \usepackage{fontspec}
\fi

\titlespacing*{\section}{0pt}{0pt}{0pt}
\titlespacing*{\subsection}{0pt}{0pt}{0pt}
\titleformat*{\section}{\normalsize\bfseries}
\titleformat*{\subsection}{\normalsize\bfseries}
\DeclareCaptionLabelSeparator{nature}{\space|\space}
\makeatletter
\renewcommand\@biblabel[1]{#1.}

\def\@cite#1#2{(\textit{#1\if@tempswa, #2\fi})}
\makeatother

\renewenvironment{abstract}{%
  \noindent
}{\par\vspace{1.25em}}

\newenvironment{addendum}{%
  \section*{Acknowledgements}
  \small\begin{description}
  \setlength{\leftmargin}{0pt}
  \setlength{\labelsep}{0.5em}
  \setlength{\itemsep}{0.25em}
}{\end{description}\normalsize}

\begin{document}
\onehalfspacing%

\begin{center}
{\Large\bfseries 
Atomic-scale alignment with optical Fisher information routers
\par}
\vspace{0.75em}
{\normalsize Lipeng Wan$^{1,6,*}$, Zhuang Ye$^{1,6}$, Benquan Wang$^{2,6}$, Maximilian Weimar$^{4}$, Ziyang Chen$^{1}$, Daomu Zhao$^{5}$, Stefan Rotter$^{4}$, Yijie Shen$^{2,3,*}$, Tianbao Yu$^{1,*}$
\par}
\vspace{0.25em}
{\itshape\small $^{1}$School of Physics and Material Science \& Jiangxi Provincial Key Laboratory of Photodetectors, Nanchang University, Nanchang 330031, China\/\par}
{\itshape\small $^{2}$Centre for Disruptive Photonic Technologies, School of Physical and Mathematical Sciences, Nanyang Technological University, Singapore 637378, Singapore\/\par}
{\itshape\small $^{3}$School of Electrical and Electronic Engineering,
Nanyang Technological University, Singapore 639798, Singapore\/\par}
{\itshape\small $^{4}$Institute for Theoretical Physics, Vienna University of Technology (TU Wien), A-1040 Vienna, Austria\/\par}
{\itshape\small $^{5}$Zhejiang Key Laboratory of Micro-Nano Quantum Chips and Quantum Control, School of Physics, Zhejiang University, Hangzhou 310058, China\/\par}
{\itshape\small $^{6}$These authors contributed equally.\/}
\end{center}
\vspace{0.75em} 
\section*{ABSTRACT}
\begin{abstract}

Modern lithography prints planar structures down to single-digit nanometres, yet assembling them into multilayer architectures demands an interlayer alignment error substantially less than the feature size itself, a bottleneck restricting emerging nanodevices and related technologies over the past decade~\cite{Geim2013Heterostructures,ref23,Daudlin2025,Ouyang2024SingularNanolaser,PalmieriCapasso2026Metasurfaces}. Here, we demonstrate atomic-scale optical alignment metrology using a bilayer nanomarker, comprising a nanostructured diffractive layer and a silicon nanoscatterer. Interlayer optical interaction governs the source of relative offset information, encoding their alignment into information-rich channels. By capturing this routed Fisher information response, we experimentally achieve hardware-level alignment with an error of 72~pm, on the order of the Bohr radius. These results establish an information-routing paradigm for high-precision alignment, pushing the boundary of 3D nanointegration and nanotechnology towards the atomic scale.
\end{abstract}
\section*{MAIN TEXT}
State-of-the-art lithography defines planar nanostructures with single-digit-nanometre critical dimensions; yet assembling them into functional three-dimensional architectures demands an interlayer alignment budget far tighter than the feature size itself~\cite{Kim2026CPO,ref24,Liu2025Flash}. How accurately can two independently fabricated nanostructures be aligned? Bridging this dimensional gap remains a central challenge across nanoscience, constraining the scaling of multilayer integrated nanodevices~\cite{Kang2017Assembly,Liu2008Metamaterials} and impeding access to emergent interlayer effects governed by sub-nanometre alignment~\cite{ref7,Jayachandran2024Integration}.

Light enables precise, non-contact measurements~\cite{ref1,ref2,ref3,ref4}, and machine learning now decodes subtle signatures in complex structured light~\cite{Zhang2025Structured,Shen2024Skyrmions} to achieve deep-subwavelength sensing~\cite{ref26,Wang2025OpticalNet} and track picometre-scale vibrations of individual nanowires~\cite{ref25}. Concurrently, theoretical advances have established Fisher information (FI) as a fundamental bound in optical measurements~\cite{Bouchet2021Optimizing,Koppell2021Information,Horodynski2021Invariance,Bouchet2023Temporal,ref12,Feldman2025Fano,Grant2026Environment}, revealing how environmental field shaping governs FI flow for single-object localization~\cite{ref10,ref11}. Yet multilayer heterogeneous nanostructures pose a fundamentally distinct metrological challenge~\cite{Yang2023Integration}. Multilayer alignment extracts a hidden interlayer overlay within a coupled, absorptive electromagnetic environment, and this weak interlayer signature is simultaneously masked by intense symmetric background noise.

Here, we report on atomic-scale alignment using a hardware-level FI bilayer nanomarker, which combines a nanostructured diffractive layer and a silicon nanoscatterer on independently fabricated layers. An odd-parity differential response then converts the routed sensitivity into the alignment readout (see Fig.~1). 
Full-wave simulations of FI flux and experimentally measured linear Fisher information (LFI) reveal that optical energy and alignment information are spatially decoupled at the nanoscale.
In the developed prototype, 
reading out the most informative halo channel yields an alignment error of 72~pm, below one-third of the Si–Si bond length, without any neural-network training. Over a 60-nm benchmark scan, the routed information channel readout achieves a lower error than four standard residual-network baselines~\cite{So2026PriorInformationMetrology,Wang2026AlignmentFreeMetrology} applied to the same images, providing a basis for optical feedback in multilayer assembly at the picometre scale. 

\begin{figure}[t]
\centering
\includegraphics[width=1\textwidth]{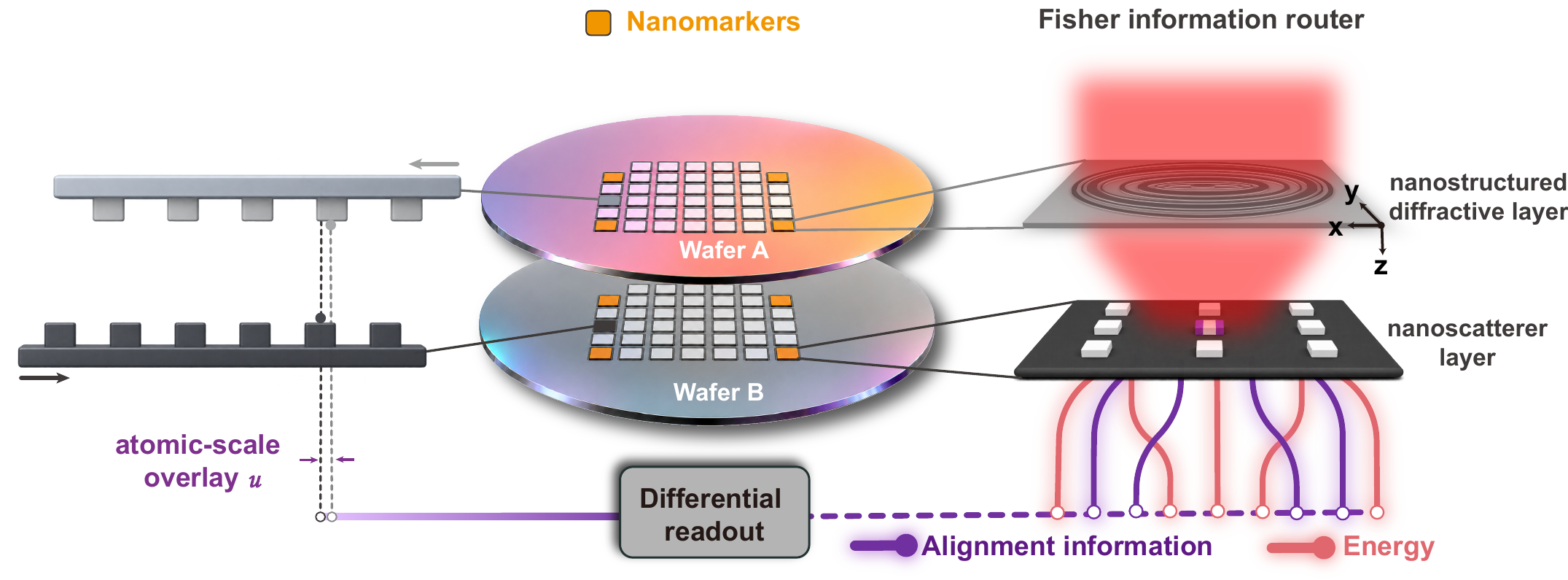}
\caption{\textbf{Concept of FI routing for atomic-scale metrology.} During multilayer integration, two wafers (A and B) carrying functional nanodevices (grey) are aligned via dedicated nanomarkers (orange); their lateral interlayer overlay $u$ defines the alignment error. Each nanomarker pair forms a Fisher information router (right) comprising a diffractive layer on wafer A and a nanoscatterer layer on wafer B. Illuminated along the $z$ axis, the diffractive layer projects a structured light field (red) onto the nanoscatterer layer, generating an alignment-information signal (purple). Upon transmission, alignment information (purple lines) propagates separated from the optical energy (red lines) into optical channels. A differential readout selectively collects the information-rich channels (purple dashed line) to determine the atomic-scale overlay $u$.}
\end{figure}

\subsection*{Results}
\subsection*{Mechanism of FI routing in a heterogeneous bilayer}
We address this challenge with a bilayer marker whose two independently fabricated layers play complementary roles (Fig.~1). The first is an aluminium nanodiffractive layer, a 100-nm-thick Al film patterned with concentric transparent zones following a binary superoscillatory-lens architecture~\cite{Berry2006Superoscillations,ref13} (Methods). The multiple transverse-wavevector ($k_\perp$) components it transmits interfere to project a structured field onto the second layer: a bright central lobe surrounded by concentric halo rings, separated by dark nodal troughs. Because the field reverses phase across these nodal lines, the rings divide the field into discrete radial zones with alternating reference phase. The second layer is a 200-nm-thick square silicon nanoscatterer, whose high refractive index and low absorption at the operating wavelength $\lambda$ make it a strong yet low-loss scatterer. We define the lateral overlay $u = x_{\mathrm{Si}} - x_{\mathrm{Al}}$ along $\hat{\mathbf{x}}$ as the signed displacement of the silicon nanoscatterer relative to the aluminium nanodiffractive layer. The $\hat{\mathbf{x}}$ and $\hat{\mathbf{y}}$ axes are physically equivalent due to the fourfold symmetry of the configuration, and an overlay along $\hat{\mathbf{y}}$ follows the same mechanism. The total field is $\mathbf{E}(\mathbf{r}; u) = \mathbf{E}_{\mathrm{Al}}(\mathbf{r}) + \mathbf{E}_s(\mathbf{r}; u)$, where $\mathbf{E}_{\mathrm{Al}}$ is the field of the aluminium layer and $\mathbf{E}_s$ is the field contributed by the silicon.

As the lateral overlay $u$ varies, the two vertical sidewalls of the silicon nanoscatterer perpendicular to $\hat{\mathbf{x}}$ move across this stationary $k_\perp$-engineered landscape, replacing background medium with silicon at the right sidewall $\Gamma_R$ ($\mathbf{r}_R$) and silicon with background at the left sidewall $\Gamma_L$ ($\mathbf{r}_L$). Combining shifting-boundary perturbation theory~\cite{Johnson2002Perturbation} with Lorentz reciprocity (Methods and Supplementary Note~1) reveals that the first-order intensity slope at an image point $\mathbf{r}_d$ stems from self-referenced interferometry, $\partial_u I(\mathbf{r}_d) = 2\operatorname{Re}\!\left[\mathbf{E}^*(\mathbf{r}_d) \cdot \partial_u \mathbf{E}_s(\mathbf{r}_d)\right]$, driven by differential scattering between the two sidewalls:
\begin{equation}
\partial_u \mathbf{E}_s(\mathbf{r}_d) \propto \Delta\varepsilon \Big[ \mathsf{G}(\mathbf{r}_d, \mathbf{r}_R)\mathbf{E}(\mathbf{r}_R) - \mathsf{G}(\mathbf{r}_d, \mathbf{r}_L)\mathbf{E}(\mathbf{r}_L) \Big],
\label{eq:alignment_slope}
\end{equation}
where $\Delta\varepsilon = \varepsilon_{\mathrm{Si}} - \varepsilon_{\mathrm{bg}}$ is the permittivity contrast, $\mathbf{E}(\mathbf{r}_{R,L})$ is the effective local total field driving each sidewall, and $\mathsf{G}(\mathbf{r}_d, \mathbf{r}_{R,L})$ is the Green tensor of the full bilayer and imaging optics. Equation~\eqref{eq:alignment_slope} shows that the bilayer operates as an integrated interferometer. While the nanoscatterer sidewalls supply opposite-sign information sources weighted by $\Delta\varepsilon$, the diffractive layer simultaneously sets their local drive $\mathbf{E}$ and shapes the channel-resolved reference field $\mathbf{E}^*(\mathbf{r}_d)$ as a built-in oscillator, eliminating an external reference arm.
\begin{figure}[t]
\centering
\includegraphics[width=\linewidth,keepaspectratio]{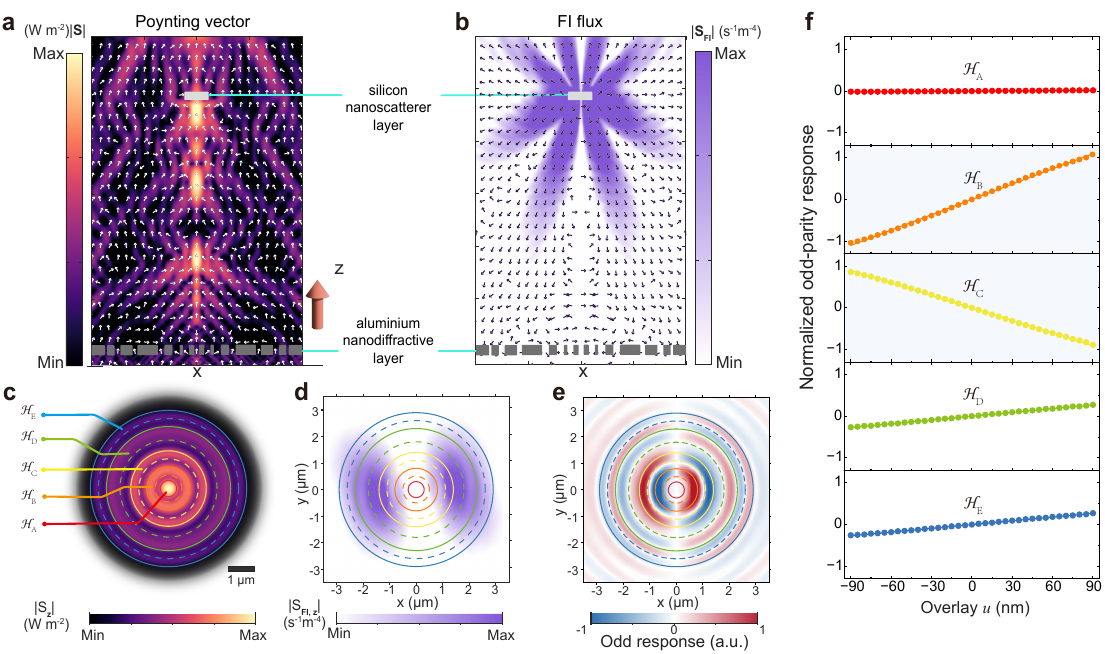}
\caption{\textbf{Simulated energy and FI fluxes and channel-resolved odd-parity response.}
\textbf{a,b,} Longitudinal $x$--$z$ distributions of the magnitudes of the optical-energy flux, $|\mathbf{S}|$ (\textbf{a}), and FI flux, $|\mathbf{S}_{\mathrm{FI}}|$ (\textbf{b}) for the alignment of the silicon nanoscatterer and aluminium diffractive layer. Arrows indicate the local flux directions.
\textbf{c,d,} Detection-plane distributions of the magnitudes of the longitudinal components of the electromagnetic energy flux, $|S_{z}|$ (\textbf{c}), and FI flux, $|S_{\mathrm{FI},z}|$ (\textbf{d}).
\textbf{e,} Detection-plane map of the odd-parity response. Coloured annular contours in \textbf{c--e} mark the five readout channels, $\mathcal{H}_{\mathrm{A}}$--$\mathcal{H}_{\mathrm{E}}$, from the innermost to the outermost annulus.
\textbf{f,} Normalised odd-parity response versus interlayer overlay, $u$, for each channel; colours correspond to those in \textbf{c--e}. Scale bar in \textbf{c}, $1~\mu\mathrm{m}$.}
\end{figure}
Equation~\eqref{eq:alignment_slope} explains why optical energy and alignment information follow distinct physical pathways through the heterogeneous bilayer. Whereas optical energy is carried by the total field, alignment sensitivity originates exclusively at the moving nanoscatterer sidewalls $\Gamma_R$ and $\Gamma_L$, which radiate the parameter-derivative wave $\partial_u\mathbf{E}_s$ that transports FI through three-dimensional space. Because these two boundary sources radiate with opposite signs across the nanoscatterer width, their contributions cancel destructively along the forward optical axis ($k_\perp \to 0$) and stream into oblique, higher-$k_\perp$ angular channels. Alignment information is therefore physically expelled from the energy-dense optical axis and routed into off-axis propagation channels prior to detection. In the image plane, this routed derivative wave overlaps the concentric, phase-alternating halos generated by the aluminium layer, where self-referenced interference converts the propagated complex-field FI into channel-resolved intensity slopes while bypassing the intense symmetric background of the central core. 
\begin{figure}[t]
\centering
\includegraphics[width=1\textwidth]{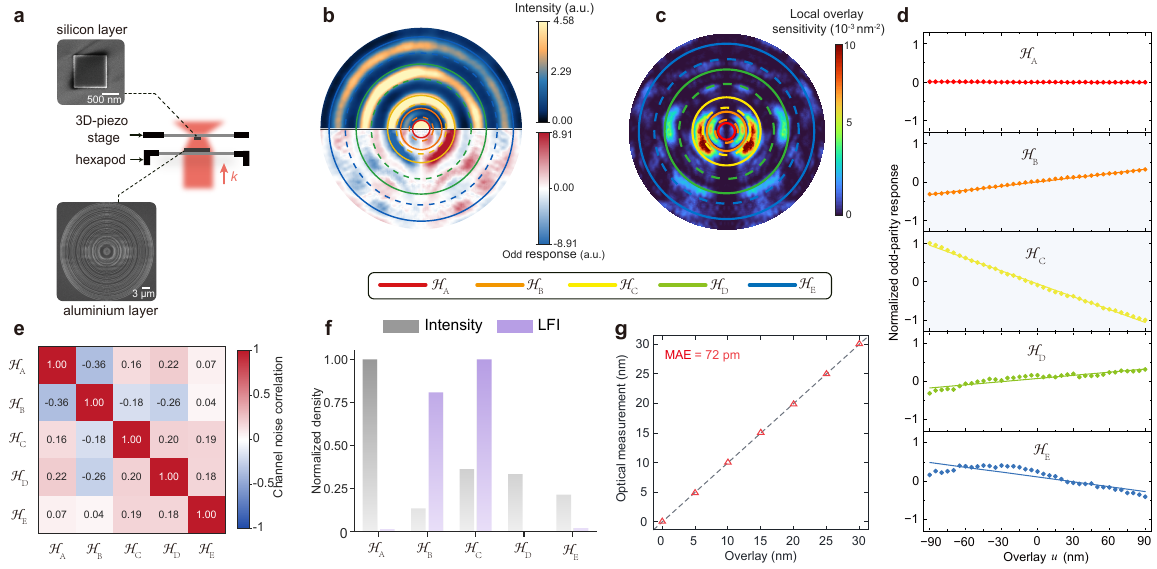}
\caption{\textbf{Experimental channel-resolved overlay metrology.}
\textbf{a,} Bilayer measurement configuration. Scanning electron micrographs show the silicon nanoscatterer (top) and the planar aluminium nanodiffractive layer (bottom), mounted on a three-axis piezoelectric stage and a hexapod, respectively. $\mathbf{k}$ denotes the illumination wavevector.
\textbf{b,} Measured image-plane intensity (upper half) and odd-parity alignment response (lower half). Coloured contours identify the five concentric intensity halos.
\textbf{c,} Spatial map of local overlay information.
\textbf{d,} Normalised asymmetry of each halo as a function of overlay $u$.
\textbf{e,} Noise correlation matrix of the five channel readouts.
\textbf{f,} Normalised intensity and LFI densities across the five annular channels. The channel-resolved responses agree well with the theoretical and simulation predictions.
\textbf{g,} Probed relative displacement (red triangles) versus reference overlay along the identity line (grey dashed). MAE, mean absolute error.}
\end{figure}
\subsection*{Energy--information decoupling in odd-parity alignment channels}
To reveal how the bilayer physically separates parameter sensitivity from optical power in three dimensions prior to detection, we perform full-wave simulations comparing the Poynting energy flux with the full-field FI flux, $\mathbf{S}_{\mathrm{FI}} = \frac{2}{\hbar\omega}\operatorname{Re}\!\left[(\partial_u \mathbf{E}_\omega)^* \times \partial_u \mathbf{H}_\omega\right]$, where $\mathbf{E}_\omega$ and $\mathbf{H}_\omega$ are the complex electromagnetic fields at angular frequency $\omega$ and $\hbar$ is the reduced Planck constant~\cite{ref10,ref11}. 
Formulated under ideal coherent shot-noise statistics, $\mathbf{S}_{\mathrm{FI}}$ traces how parameter-induced wavefield perturbations propagate across transverse wavevector channels (Supplementary Note~2).
Whereas the $k_\perp$ components diffracted by the concentric diffractive zones converge in phase on the symmetry axis, concentrating the energy flux $\mathbf{S}$ near the optical axis (Fig.~2a), 
the FI flux $\mathbf{S}_{\mathrm{FI}}$, which tracks the alignment sensitivity carried by the complete complex wavefield, is steered away from these on-axis maxima into oblique pathways (Fig.~2b). In the detection plane, the longitudinal energy flux $|S_z|$ correspondingly forms a bright central core ringed by concentric halos (labelled $\mathcal{H}_{\mathrm{A}}\text{--}\mathcal{H}_{\mathrm{E}}$ from the centre outwards; Fig.~2c), while the longitudinal FI flux $|S_{\mathrm{FI},z}|$ is depleted at the centre and routed into off-axis halo channels (Fig.~2d). 
Side-by-side comparison of the energy- and information-flow maps thus directly visualises spatial energy--information decoupling.

Although the longitudinal flux density $|S_{\mathrm{FI},z}|$ quantifies propagated complex-field sensitivity, practical optical measurement relies on intensity-only detection. Comparing the overlay sensitivity of the axial energy flux, $|\partial S_z/\partial u|$, with $|S_{\mathrm{FI},z}|$ shows that narrow arcs of high sensitivity to overlay partially overlap the broader off-axis lobes of FI flow along $x$ (Supplementary Fig.~S1).
To extract this subtle alignment-sensitive asymmetry, 
we take the intensity differential response of the $p$-th halo, termed its odd-parity response (Fig.~2e),
\begin{equation}
\mathcal{O}_p(u) = \iint_{\mathcal{H}_p} W_p(\mathbf{r}_d) I(\mathbf{r}_d; u)\,\mathrm{d}^2\mathbf{r}_d,
\label{eq:odd_projection}
\end{equation}
where the spatial filter $W_p$ takes values of $+1$ ($x_d > 0$) and $-1$ ($x_d < 0$) (Supplementary Note~1). Simulated readout curves (Fig.~2f) confirm the predicted channel hierarchy: the power-dominant central zone $\mathcal{H}_{\mathrm{A}}$ yields only a weak differential slope, whereas outer halos $\mathcal{H}_{\mathrm{B}}$ and $\mathcal{H}_{\mathrm{C}}$ deliver steep, monotonic responses. Such spatial-mode-selective readout preserves parameter information that would otherwise vanish in bucket or bright-spot measurements~\cite{Tsang2016Superresolution}, echoing concepts in signal-amplified quantum sensing~\cite{ref22} and differential atom interferometry~\cite{ref21}.

\subsection*{FI-guided picometre-scale interlayer alignment}
We experimentally demonstrate this protocol using independently fabricated Al and Si nanolayers stacked in a home-built dual-nanostage assembly (Fig.~3a and Supplementary Fig.~S3), combining hexapod alignment of the aluminium layer with three-axis piezoelectric scanning of the Si nanoscatterer. Under coherent illumination, a CMOS camera records the transmitted intensity while the overlay $u$ is scanned above a mechanical stability floor of $16\,\mathrm{pm}$ in Allan deviation (Supplementary Note~7).
The measured intensity reproduces the simulated concentric halos (Fig.~3b), 
yielding the odd-parity observables $\mathcal{O}_p(u)$ for each ring $p$ (Methods). 
While the flow of FI $\mathbf{S}_{\mathrm{FI}}$ shows where the field is sensitive to alignment under shot-noise-limited conditions, practical measurements are governed by non-Poissonian optical noise, and evaluating the exact FI thus requires reconstructing the full high-dimensional measurement likelihood, which is experimentally intractable. We therefore approximate the experimentally accessible sensitivity via an estimate of the LFI
~\cite{ref12}, $J_{\mathrm{L}}(u) = [\partial_u \boldsymbol{\mu}(u)]^{\mathsf{T}} \boldsymbol{\Sigma}^{-1}(u) [\partial_u \boldsymbol{\mu}(u)]$, using the empirical mean vector $\boldsymbol{\mu}(u)$ and noise covariance matrix $\boldsymbol{\Sigma}(u)$ without requiring full likelihood reconstruction (Methods).

Evaluating this LFI on the odd-parity response of individual pixel pairs on opposite sides of the halo axis maps the local overlay information across the detection plane, showing that noise-normalised sensitivity concentrates in off-axis halo lobes rather than the bright central core (Fig.~3c; Supplementary Note~3). Crucially, the odd-parity readout exploits strong noise correlations between these paired pixels to cancel common-mode intensity fluctuations and thermal drift while preserving the antisymmetric alignment signal.

The measured $\mathcal{O}_p(u)$ curves match full-wave predictions (Fig.~3d), and translating the silicon nanoscatterer outside the structured illumination zone of the aluminium nanodiffractive layer suppresses the response across all halos (Supplementary Note~8), confirming genuine interlayer optical coupling. Inter-channel noise correlations among the halo readouts remain modest and repeatable across measurements (Fig.~3e; Supplementary Note~10). Comparing optical power density against measured LFI density across the rings (Fig.~3f) experimentally establishes energy--information decoupling: $\mathcal{H}_{\mathrm{A}}$ concentrates optical intensity, whereas $\mathcal{H}_{\mathrm{B}}$ and $\mathcal{H}_{\mathrm{C}}$ dominate alignment information density. Harvesting the most informative channel $\mathcal{H}_{\mathrm{C}}$, we achieve a mean absolute prediction error of \mbox{$103\,\mathrm{pm}$} (below half the Si--Si bond length of $235\,\mathrm{pm}$) under leave-one-position-out cross-validation. Direct evaluation via the linear estimator yields a residual mean absolute error (MAE) of $72\,\mathrm{pm}$, comparable to the atomic Bohr radius ($a_0 = 53\,\mathrm{pm}$; Fig.~3g).
To independently validate the repeatability, we apply the same setting to a separately acquired scan along the orthogonal direction $\hat{\mathbf{y}}$, which likewise yields a picometric alignment readout with an MAE of $81\,\mathrm{pm}$ (Supplementary Fig.~S8). During the $y$ scan, the $y$-odd readout responded while the $x$-odd readout remained nearly flat (Supplementary Note~9 and Supplementary Fig.~S7), demonstrating the potential of our technique for two-dimensional alignment.

\subsection*{Direct optical probing of interlayer alignment without data training}
To benchmark physical information routing against data-driven computational inference, we compare direct channel readout with deep convolutional neural network estimators trained on full-frame intensity images from a separate 60-nm benchmark scan (Fig.~4a). This dataset is used to compare the FI routing readout with pretrained and non-pretrained ResNet-18 and ResNet-34 estimators (Supplementary Note~6). Over this wider 60-nm scan, the linear FI-routing readout yields an MAE of 349~pm (Fig.~4b), with most positions showing substantially smaller residuals and a few discrete outliers reaching $\sim 1\,\mathrm{nm}$ (at $20\,\mathrm{nm}$ and $45\,\mathrm{nm}$). Relative to the shorter 30-nm scans ($72\,\mathrm{pm}$ along $x$ and $81\,\mathrm{pm}$ along $y$), these larger residuals can be attributed to higher-order odd-parity deviations and accumulated relative drift. Crucially, this perturbation-bearing, wider-range scan serves as a common challenging benchmark on which the four ResNet estimators yield overlay errors ranging from 700 to 3092~pm (Fig.~4c–e), with substantial dependence on network depth and pretraining strategy. We selected ResNet as a representative learning-based baseline because its residual architectures are among the widely used image-regression backbones and have served as estimators and benchmarks in recent deep-learning-enabled optical nanometrology~\cite{So2026PriorInformationMetrology,Wang2026AlignmentFreeMetrology}. Each network is trained either from random initialisation or from weights pretrained on ImageNet, a large-scale, publicly available natural-image dataset. The non-pretrained network achieves a smaller error, and pretraining therefore provides no systematic improvement for this system-specific optical response. This agrees with reports that pretraining on such generic datasets offers little benefit when the target domain departs from natural images or demands fine-grained discrimination~\cite{He2019RethinkingImageNetPretraining}. Thus, while large-scale image datasets have driven progress in generic end-to-end vision models, translating this progress into picometre-scale optical metrology under limited calibration data remains challenging, further underscoring the need for an estimator constructed directly from the Fisher information of the optical channels.
\begin{figure}[t]
\centering
\includegraphics[width=1\textwidth]{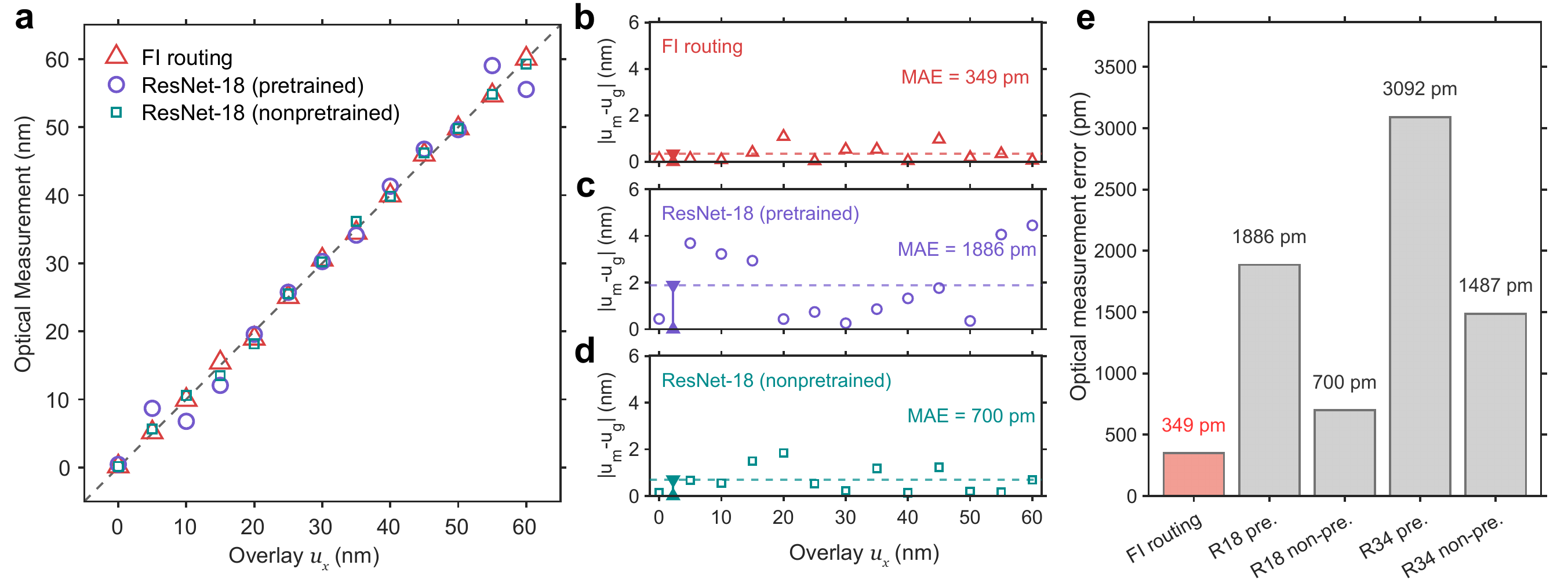}
\caption{\textbf{Direct alignment readout from an information-rich optical channel.}
\textbf{a,} Probed overlay versus reference overlay for the FI routing and representative neural-network estimators.
Alignment error for \textbf{b,} FI routing, \textbf{c,} pretrained ResNet-18 and \textbf{d,} non-pretrained ResNet-18. Dashed horizontal lines indicate the corresponding MAE.\@
\textbf{e,} Alignment error for the FI routing and four neural-network implementations over the same 60-nm overlay range.}\label{fig:FIflow_AI_comparison}
\end{figure}

Improving the performance of such end-to-end image-regression networks typically requires larger labelled calibration datasets, physics-informed feature extraction, task-specific architecture tuning and careful regularisation, as over-parameterised training can degrade transmitted FI via noise overfitting~\cite{ref8,ref12}. In practical nanofabrication workflows, acquiring dense sub-nanometre labelled trajectories and recalibrating high-dimensional networks against drifts in illumination, focus or wafer reflectance can introduce substantial overhead.

FI routing gives direct hardware output by embedding parameter selection directly into nanoscale electromagnetic behaviour. Whereas computational sensing records an unoptimised intensity image and relies on post-acquisition algorithms to isolate weak parameter signatures, our coupled bilayer concentrates overlay sensitivity into symmetry-protected off-axis channels prior to detection, requiring only a fixed differential readout. Shifting task specificity from digital post-processing to wave physics delivers superior picometre-scale accuracy without training datasets or high-dimensional inference.

\subsection*{DISCUSSION}
We have developed a technique that enables picometre-scale alignment between two heterogeneous nanostructured layers, achieving an alignment error of 72~pm.
Standard multilayer nanofabrication relies on imaging alignment markers, where accuracy is commonly improved by maximizing photon collection, increasing numerical aperture or resolving sharper image features, reaching an accuracy of several nanometres. Recent schemes provide important benchmarks: interference-pattern fitting has enabled alignment with nanometre-scale accuracy~\cite{ref20}, while another approach, based on quasi-bound-state methods, has demonstrated symmetry-to-spectrum transduction at several discrete offsets in the tens of nanometres~\cite{ref19}. 
Our approach demonstrates a different strategy by configuring the Al\textendash{}Si bilayer as an experimentally realised FI router, operating directly on the optical response of the heterogeneous nanostructures.
The overlay is thus read out from the information-rich channels rather than from the energy-rich region that carries most of the photons.

Such alignment metrology is governed by a human-designed FI router, and the resulting readout is intrinsically learning-free, interpretable, and experimentally compact. By relying on a deterministic optical response rather than a data-driven algorithm, this architecture circumvents the calibration limitations of generic end-to-end deep-learning estimators, avoiding a reliance on vast training datasets, empirical model selection, and unpredictable domain-transfer control~\cite{Belthangady2019Pitfalls}. 

While demonstrated here in a nanostructured Al–Si bilayer system, the concept of FI routing is not tied to aluminium and silicon, and can be extended to a broad spectrum of metrological applications,
including nanometric displacements~\cite{Yuan2019OpticalRuler}, picometre-scale interlayer deformations~\cite{Zhang2026Interlayer}, and metrology in van der Waals heterostructures~\cite{Inbar2023QuantumTwistingMicroscope}, where sub-nanometre interlayer registry determines unconventional correlated and superconducting phases~\cite{Cao2018UnconventionalSuperconductivity}.

Atomically precise fabrication requires a fundamental shift in measurement infrastructure, especially as nano and quantum devices scale down to dimensions where a single atom's variation dictates performance. Achieving this Bohr-radius-level metrology non-invasively bridges the long-standing divide between slow, near-field atomic probes—such as scanning tunnelling and electron microscopy—and high-throughput wafer-level optics, laying a measurement foundation for closed-loop atomic-scale manufacturing, unlocking the possibilities of electronic–photonic AI hardware~\cite{Daudlin2025}, semiconductor–CMOS integration~\cite{Liu2025Flash},  stacked metasurfaces~\cite{Oh2026BilayerMetasurfaces,Yun2026MetasurfaceWaveguides}, and the
next-generation platforms such as 3D chiplets~\cite{DasSharma2024UCIe3D} and atomic-scale neuromorphic chips~\cite{Yan2023MoireSynapticTransistor}.

\vspace{\baselineskip}
\begin{singlespace}
\bibliographystyle{naturemag-fullauthors}
\bibliography{references}
\end{singlespace}

\clearpage
\section*{METHODS}

\subsection*{Interlayer-overlay transduction into optical channels}

At the operating wavelength $\lambda$ ($k_0 = 2\pi/\lambda$), the total electric field
$\mathbf{E}(\mathbf{r};u) = \mathbf{E}_{\mathrm{Al}}(\mathbf{r}) + \mathbf{E}_s(\mathbf{r};u)$
satisfies the vector wave equation of the coupled bilayer and collection optics with relative
permittivity $\varepsilon(\mathbf{r};u)$.
Because the aluminium nanodiffractive layer is stationary ($\partial_u\mathbf{E}_{\mathrm{Al}} = \mathbf{0}$),
an infinitesimal shift of the silicon nanoscatterer along $\hat{\mathbf{x}}$ perturbs the
permittivity only across its right and left flanks, $\Gamma_R$
($\hat{\mathbf{n}}\cdot\hat{\mathbf{x}} > 0$) and $\Gamma_L$
($\hat{\mathbf{n}}\cdot\hat{\mathbf{x}} < 0$), where $\hat{\mathbf{n}}$ is the outward unit
normal on $\partial\Omega_{\mathrm{Si}}$.
Treating the normal-field discontinuity at the high-contrast silicon--background interface
with shifting-boundary perturbation theory~\cite{Johnson2002Perturbation}, together with Lorentz reciprocity,
$\mathsf{G}^{\mathsf{T}}(\mathbf{r}_d,\mathbf{r}) = \mathsf{G}(\mathbf{r},\mathbf{r}_d)$,
which also holds for the absorbing aluminium layer, gives the first-order derivative of the
scattered field at an image-plane point $\mathbf{r}_d$ (Supplementary Note~1):
\begin{equation}
  \partial_u\mathbf{E}_s(\mathbf{r}_d) = k_0^2\,\Delta\varepsilon
  \left[\int_{\Gamma_R}\mathsf{G}(\mathbf{r}_d,\mathbf{r}^+)\,\mathbf{E}(\mathbf{r}^-)\,
  \mathrm{d}S_x
  - \int_{\Gamma_L}\mathsf{G}(\mathbf{r}_d,\mathbf{r}^+)\,\mathbf{E}(\mathbf{r}^-)\,
  \mathrm{d}S_x\right],
  \label{eq:methods_dEs}
\end{equation}
where $\Delta\varepsilon = \varepsilon_{\mathrm{Si}} - \varepsilon_{\mathrm{bg}}$,
$\mathrm{d}S_x = |\hat{\mathbf{n}}\cdot\hat{\mathbf{x}}|\,\mathrm{d}S$ is the
$\hat{\mathbf{x}}$-projected area element (equal to $\mathrm{d}S$ for vertical sidewalls),
and $\mathbf{r}^-$ and $\mathbf{r}^+$ denote points just inside the silicon and just outside
in the background, respectively.
$\mathsf{G}$ is the Green tensor of the full system, including multiple scattering between
the two layers and the imaging optics, defined by
$\nabla\times\nabla\times\mathsf{G} - k_0^2\varepsilon\,\mathsf{G}
= \mathsf{I}\,\delta(\mathbf{r}-\mathbf{r}')$.
Because $\mathbf{E}$ is the total field of the coupled bilayer and the one-sided limits
account for the interface discontinuity, Eq.~\eqref{eq:methods_dEs} does not rely on a
weak-scattering Born approximation.

Representing each integral by its value at a characteristic point $\mathbf{r}_R$ or
$\mathbf{r}_L$ on the corresponding flank, with
$\mathsf{G}_{R,L} \equiv \mathsf{G}(\mathbf{r}_d,\mathbf{r}_{R,L})$ and
$\mathbf{E}_{R,L} \equiv \mathbf{E}(\mathbf{r}_{R,L})$, recovers Eq.~(1) of the main text.
The camera detects this signal through interference with the total field at $\mathbf{r}_d$:
for the optical intensity $I(\mathbf{r}_d;u) = |\mathbf{E}(\mathbf{r}_d;u)|^2$, the
first-order slope is
$\partial_u I(\mathbf{r}_d) = 2\,\mathrm{Re}\bigl[\mathbf{E}^*(\mathbf{r}_d)\cdot
\partial_u\mathbf{E}_s(\mathbf{r}_d)\bigr]$, with
$\mathbf{a}\cdot\mathbf{b} = \sum_\alpha a_\alpha b_\alpha$.
Because this reference field carries concentric halo structure, the boundary-generated overlay
signal is distributed over the concentric halo channels.
Equation~(3) interprets the origin of the overlay information signal, and quantitative
responses were obtained from full-wave simulations (see Numerical implementation). 

\subsection*{Estimation of LFI}

The LFI was estimated from the mean response to interlayer overlay and measured variance of a differential signal \(D\), using \(J_{\mathrm{L}} = \frac{\left[\partial_u\langle D\rangle\right]^2}{\operatorname{Var}(D)}\).
For channel readout, it was the differential readout obtained from the integrated intensities in opposing semicircles of each halo. 

Mean-response derivatives were obtained by linear fits to the position means. Variances were estimated across repeated measurements at each relative displacement and pooled over the corresponding fitting interval. Estimating the variance after forming each readout accounts for noise correlations among its contributing pixels. The halo masks and readout parameters were determined and held fixed for analysis (Supplementary Note~5). For Fig.~3f, the mean integrated intensity and halo LFI were divided by the corresponding mask area and independently normalised to their maximum across the five halos. 
\subsection*{Numerical implementation}
Three-dimensional full-wave electromagnetic simulations were performed using the finite-difference time-domain (FDTD) method to model the optical response of the relative overlay of a silicon nanoscatterer and a nanostructured aluminium mask. Perfectly matched layers were applied to all boundaries to suppress artificial reflections. The planar concentric-ring geometry of the aluminium nanodiffractive layer adopts an established binary superoscillatory-lens architecture~\cite{Berry2006Superoscillations,ref13}, positioned on a silica substrate. This architecture relies on multi-$k_\perp$ interference that creates steep lateral field gradients at the silicon nanoscatterer plane together with well-separated concentric halo channels in the image plane. The optical constants of Al and SiO$_2$ were taken from the Palik material database. The structure was illuminated from the substrate side by a right-handed circularly polarised Gaussian beam with a wavelength of 632.8~nm, propagating along the $+z$ direction. The beam waist was set to 500~\textmu{}m, corresponding to nearly uniform illumination over the nanodiffractive aperture. The dimensions of a silicon cuboid are 1~\textmu{}m $\times$ 1~\textmu{}m $\times$ 0.2~\textmu{}m. The silicon cuboid was translated along the $x$ direction from $-90$~nm to $+90$~nm in 5~nm increments. The simulated fields were subsequently filtered to retain only components within the prescribed numerical aperture of the imaging system.

The halo channels $\mathcal{H}_{\mathrm{A}}$--$\mathcal{H}_{\mathrm{E}}$ correspond to successive annular intensity lobes of the Al-Si image-plane response. The common centre and the axis dividing each halo into opposing half-annuli were determined once from the symmetry of the ensemble-averaged measurements. Within the radial interval associated with each physical halo, inner and outer boundaries were fixed during the measurements.\@ The resulting definition of all five halo channels was subsequently fixed to the scans. Full-wave simulations predicted the same information-rich halo regions and channel ordering as observed in the experiments.

\subsection*{Fabrication of the aluminium nanodiffractive layer}
The first layer was fabricated by electron-beam lithography followed by inductively coupled plasma etching of a sputtered aluminium film. The substrates were first cleaned by sequential immersion in acetone and isopropyl alcohol, rinsed with deionised water, and dried under a nitrogen flow. A 100-nm-thick aluminium film was then deposited by magnetron sputtering, and the film thickness was verified using a surface profilometer. For pattern definition, a 200-nm-thick ZEP520A electron-beam resist layer was spin-coated onto the aluminium-coated substrate and subjected to a post-apply bake. The diffractive pattern was written using electron-beam lithography with a beam current of 2~nA. After exposure, the sample was developed for 90~s and subsequently immersed in a fixing solution for 30~s. The exposed aluminium regions were then etched using an inductively coupled plasma etching system, thereby transferring the resist pattern into the 100-nm-thick aluminium layer. After etching, the residual ZEP520A soft mask was removed using methyl ethyl ketone, followed by rinsing in isopropyl alcohol.

\subsection*{Fabrication of silicon nanoscatterers}
Silicon nanoscatterers were fabricated on cleaned substrates by electron-beam lithography, chromium hard-mask transfer and inductively coupled plasma etching. The substrates were first sequentially immersed in acetone and ethanol, rinsed thoroughly with deionised water, and dried with nitrogen. A silicon thin film was then deposited by evaporation in an optical coating system, with a nominal target thickness of 200~nm. The final film thickness was measured using a surface profilometer. For lithographic patterning, a 170-nm-thick layer of ZEP520A electron-beam resist was spin-coated onto the silicon film and baked after coating. The nanoscatterer patterns were defined using electron-beam lithography with a beam current of 2~nA. After exposure, the sample was developed for 90~s and subsequently immersed in a fixing solution for 30~s. A 30-nm-thick chromium layer was then deposited by evaporation to serve as a hard mask. Lift-off was performed in heated acetone, leaving the patterned Cr mask on the silicon surface. The exposed silicon regions were etched using an inductively coupled plasma etcher, transferring the Cr-mask pattern into the 200-nm-thick silicon layer. After etching, the residual chromium mask was removed by immersing the sample in a chromium etchant, yielding the final silicon nanoscatterer structures. The optical constants of the evaporated silicon film were characterised by spectroscopic ellipsometry, yielding a complex refractive index of $\tilde{n}_{\mathrm{Si}} = 3.73 + 0.03\mathrm{i}$ at the operating wavelength $\lambda=632.8$~nm.

\subsection*{Experimental setup, bilayer positioning and alignment scan measurements}
A stabilised He--Ne laser (Newport N-STP-912) was used as the illumination source, with a beam width far exceeding the aperture of the aluminium nanodiffractive layer to provide nearly uniform illumination across the marker. The beam was polarisation-conditioned using a linear polariser and a quarter-wave plate to generate circularly polarised illumination. Circular polarisation was used to suppress orientation-dependent contrast from the incident polarisation. After transmission through the bilayer architecture, the optical field was collected by a microscope objective (Nikon CFI TU Plan Apo EPI, NA = 0.9, 100$\times$) and imaged onto a CMOS camera (Dhyana D401, 16 bit, 6.5~\textmu{}m). The camera is equipped with a microscope tube lens (Navitar 7$\times$ zoom lens). The microscope magnification and camera pixel size were calibrated using a calibration cross marker. The relative lateral overlay $u$ between the two layers was set by translating the Si layer with the closed-loop piezoelectric stage, while the Al layer was held fixed on the hexapod. The hexapod was used to coarsely align the two layers and to correct for tilt or rotation between them.
The two patterned layers were first brought into coarse alignment using the microscope image of the Al diffractive and Si structures. The layers were thus kept mechanically separated throughout the measurement to avoid contact, adhesion or damage. The relative lateral position was scanned along the $x$ direction in 5-nm steps, and at each overlay position $u_q$ the transmitted intensity pattern was recorded by the CMOS camera.
For each recorded image, the odd-parity channel readout $\mathcal{O}_p(u_q)$ was extracted via the differential optical response between opposing half-annuli of each halo, using fixed masks defined once from calibration (Supplementary Note~5). The reference overlay was defined relative to the initial scan position after coarse alignment. Absolute geometric zero was not independently calibrated in these measurements, but could be established by calibrating the readout against an independently characterised reference overlay. The intrinsic $\mathcal{C}_2$ symmetry of the bilayer also provides a basis for adapting the standard $0^\circ/180^\circ$ rotation protocol used in wafer-level overlay metrology to quantify and correct tool-induced shift (TIS)~\cite{Stocker2007OverlayStandard}. 
The reference overlay was provided by a closed-loop piezoelectric nanopositioning stage (P-527.3CD, Physik Instrumente) equipped with an integrated capacitive position sensor. 
The test report for this stage (serial no.~124055101) gives a linearity error of $0.004\%$ over the full $200\text{-}\mu\mathrm{m}$ $X$ travel. Between $70$ and $130\ \mu\mathrm{m}$, where the scans were made, the slope of the deviation curve corresponds to a local scale error of at most $1.2 \times 10^{-4}$, or $4\ \mathrm{pm}$ over a $30\text{-}\mathrm{nm}$ scan. Set-point tracking ($18\ \mathrm{pm}$; Supplementary Fig.~S5) and the overlapping Allan deviation ($16\ \mathrm{pm}$ at $\tau = 10\ \mathrm{s}$; Supplementary Fig.~S4 and Supplementary Note~7) were recorded to show the stability.

The illumination power and exposure time were chosen to avoid camera saturation while maintaining sufficient signal in the halo channels. 
The entire experimental setup was mounted on a pneumatically floating optical table and operated under controlled environmental conditions.
During scanning, all the necessary steps, including interlayer overlay control of the samples, coarse alignment and image acquisition, were automated by a computer.
\vspace{\baselineskip}

\begin{addendum}
\item[Acknowledgements] L.W. acknowledges support from the National Natural Science Foundation of China (62675142), Natural Science Foundation of Jiangxi Province (20244BDF60006).
Y.S. acknowledges support from the Singapore Ministry of Education (MOE) (RG157/23 \& RT11/23), Singapore Agency for Science, Technology and Research (A*STAR) (M24N7c0080 \& H25-MRO3489), and Nanyang Assistant Professorship Start Up grant.
T.Y. acknowledges support from National Natural Science Foundation of China (12674365), Innovation leader of the Ganpo Talent Program, Jiangxi Provincial Key Laboratory of Photodetectors (2024SSY03041).
B.W. acknowledges support from Wallenberg-NTU Presidential Postdoctoral Fellowship.
M.W. and S.R. acknowledge support from the Austrian
Science Fund (FWF) through project META-INCOME
[10.55776/PIN7240924].
\@

\item[Author contributions] 
L.W., Y.S. and T.Y. conceived and supervised the project;
L.W. developed the theoretical framework with input from S.R.;
Z.Y. and L.W. performed the simulations and analytical investigations with input from M.W., D.Z., Y.S., S.R. and T.Y.;
L.W. and Z.Y. prepared the samples and carried out the experiments;
B.W. and Z.C. implemented and evaluated the neural-network benchmarks;
L.W. wrote the manuscript with input from all authors;
all authors discussed and analysed the results and approved the final manuscript. 

\item[Competing interests] The authors declare no competing interests.
\item[Correspondence] Correspondence and requests for materials should be addressed to Lipeng Wan (Lwanoptics@ncu.edu.cn), Yijie Shen (yijie.shen@ntu.edu.sg) or Tianbao Yu (yutianbao@ncu.edu.cn)\@.
\end{addendum}

\end{document}